\documentclass[10pt,twocolumn]{article}
\usepackage[letterpaper,margin=0.7in,columnsep=0.25in]{geometry}
\usepackage{microtype}
\usepackage{amsmath}
\usepackage{booktabs}
\usepackage{pgfplots}
\pgfplotsset{compat=1.17}
\usepackage[hidelinks]{hyperref}
\usepackage{url}

\usepackage{titlesec}
\titlespacing*{\section}{0pt}{6pt}{3pt}

\title{\vspace{-1.6em}\textbf{osim2mujoco: Validated Conversion of Lower-Limb\\Musculoskeletal Models from OpenSim to MuJoCo}}
\author{Wafi Sharif\\{\small Queens High School for the Sciences, New York, NY, USA}}
\date{\vspace{-2.2em}}

\begin{document}
\maketitle

\begin{abstract}
OpenSim is the standard platform for developing musculoskeletal models, and MuJoCo is a fast physics engine widely used in robotics and machine learning to simulate them. To simulate such models, OpenSim musculoskeletal models must first be converted to MuJoCo. These conversions are only useful if the converted model behaves like the original, but existing converters only check this partially. Therefore, we present osim2mujoco, which is an open-source converter for lower-limb musculoskeletal models. On top of effectively converting OpenSim models to MuJoCo models, osim2mujoco reports how far the MuJoCo model is from OpenSim for every conversion, and has a custom support report system to check if a model is able to convert to begin with. We validate osim2mujoco on three gait models by comparing kinematics, muscle paths, static muscle forces, and walking inverse dynamics with OpenSim and with the conversions of MyoConverter, an existing OpenSim-to-MuJoCo model converter, on the same models. We also test osim2mujoco on every model file distributed with OpenSim. We find that it ultimately matches OpenSim more closely than MyoConverter, converts more of OpenSim's models, and runs much faster than OpenSim. However, contact dynamics still remain an open issue.
\end{abstract}

\section{Introduction}
OpenSim \cite{delp2007,seth2018} is a software used for providing validated musculoskeletal models. However, its simulations are slow for the millions of rollouts that reinforcement learning and large-scale optimization tasks require \cite{song2021,lee2019}; this is why MuJoCo \cite{todorov2012}, a separate fast physics engine, is widely used for musculoskeletal simulations rather than OpenSim. To convert OpenSim models to MuJoCo models, O2MConverter \cite{ikkala2022} and its successor MyoConverter \cite{wang2022} have been used, as they can tune the converted parameters to match OpenSim; notably, MyoConverter's models underpin MyoSuite \cite{caggiano2022}.

However, a converted model is only useful if it behaves like the original, and current converters check this only partially. On its two bundled gait models, MyoConverter's kinematic check compares markers that the models do not contain, and its moment-arm optimization only adjusts wrapping sites, which these models do not have. Moreover, it fails on 16 of the 56 model files distributed with OpenSim. As a result, there is no measured account of how closely a converted lower-limb model matches its original OpenSim version.

To address this gap, we present osim2mujoco, a converter for lower-limb models that is built so that every property of a converted model is measured. It converts the joint, path, muscle, and contact elements that lower-limb models use, predicts if a model is able to be converted, and reports each conversion's error from OpenSim. It also transfers over different kinds of lower-limb models, from static poses to walking. We validate osim2mujoco against OpenSim and compare it with MyoConverter on the same models.

\section{Methods}

\textbf{Conversion.} osim2mujoco reads a model through the OpenSim~4.6 API and writes a MuJoCo~3.15 model; its XML translation builds on MyoConverter's \cite{wang2022}. For joints, it converts offset joint frames about the correct point, fits spline couplings over each coordinate's range, and converts polynomial axes. For muscle paths, it fits conditional and moving path points to OpenSim's muscle path and chooses wrapping sides to match OpenSim. For muscle forces, it refits force--length parameters by least squares against OpenSim's static force at activations of 0, 0.25, 0.5 and 1. Mass properties, gravity, and \texttt{<defaults>} are replicated. It also supports planar, free, ball and gimbal joints, \texttt{CoordinateLimitForce}, \texttt{PathActuator}, \texttt{PathSpring}, and contact spheres and half-spaces. For contact, the parameters are fitted to drops of the model simulated in OpenSim with Hunt--Crossley contact \cite{hunt1975}. Finally, osim2mujoco's custom support report system can predict whether a model will convert in the first place before conversion is attempted, by checking the model element by element.

\textbf{Validation.} Following verification practice for musculoskeletal models \cite{hicks2015}, each quantity is compared with OpenSim against a pass criterion set before it was measured. Kinematics, muscle paths, and static forces are compared in identical poses (1000 random poses plus a sweep of each coordinate), with coupled coordinates following their couplings in both simulators. Walking is evaluated on OpenSim's example trials; both models follow the same inverse-kinematics trajectory, and muscle lengths, moment arms, and the inverse-dynamics joint moments under the measured ground reaction forces are compared. Moment arms are scored for muscle--coordinate pairs with a peak of at least 1~mm; force errors are RMS as a percentage of maximum isometric force. As a baseline standard, we use MyoConverter's conversion of each model: its distributed output for gait10dof18musc and gait2354 \cite{delp1990}, and our run of its ported pipeline for Rajagopal~2016 \cite{rajagopal2016}. In addition, all 56 model files distributed with OpenSim are converted and checked for mass properties, limit forces, path actuators and springs, and contact geometry. Contact dynamics are tested on drops of OpenSim's WalkerModel that are specifically not used for fitting, by comparing the pelvis trajectory with OpenSim's.

\textbf{Speed.} We time 1~s of gait10dof18musc walking in both simulators, driven open-loop by computed-muscle-control excitations \cite{thelen2006} and the measured ground reaction forces (median of 5 runs). All experiments were run on Linux (Intel Xeon, 2.80~GHz, 2 vCPU). Every reported number here is generated from result files in the repository, and also reproduced upon reruns.

\section{Results}

\begin{figure}[t]
\centering
\begin{tikzpicture}
\begin{axis}[
  width=\columnwidth, height=4.3cm, ybar, bar width=4pt, ymode=log, log origin=infty, ymin=0.8, ymax=1000, symbolic x coords={Kin.,MA,$F_1$,$F_0$,Len.,ID},
  xtick=data, ylabel={MyoConverter / ours}, ylabel style={font=\small}, tick label style={font=\small}, legend style={font=\scriptsize, at={(0.5,1.03)}, anchor=south, legend columns=3, draw=none, /tikz/every even column/.append style={column sep=6pt}}, extra y ticks={1}, extra y tick style={grid=major, grid style={dashed}}, enlarge x limits=0.1]
\addplot coordinates {(Kin.,4.054) (MA,8.865) ($F_1$,3.298) ($F_0$,9.998) (Len.,41.744) (ID,1.574)};
\addplot coordinates {(Kin.,4.112) (MA,4.240) ($F_1$,4.420) ($F_0$,5.489) (Len.,32.660) (ID,1.450)};
\addplot coordinates {(Kin.,102.528) (MA,3.586) ($F_1$,2.765) ($F_0$,6.495) (Len.,39.346) (ID,10.197)};
\legend{gait10dof18musc, gait2354, Rajagopal 2016}
\end{axis}
\end{tikzpicture}
\caption{Error of MyoConverter's conversion divided by osim2mujoco's, per metric of Table~\ref{tab:main} (log scale; above 1 favors osim2mujoco).}
\label{fig:ratio}
\end{figure}
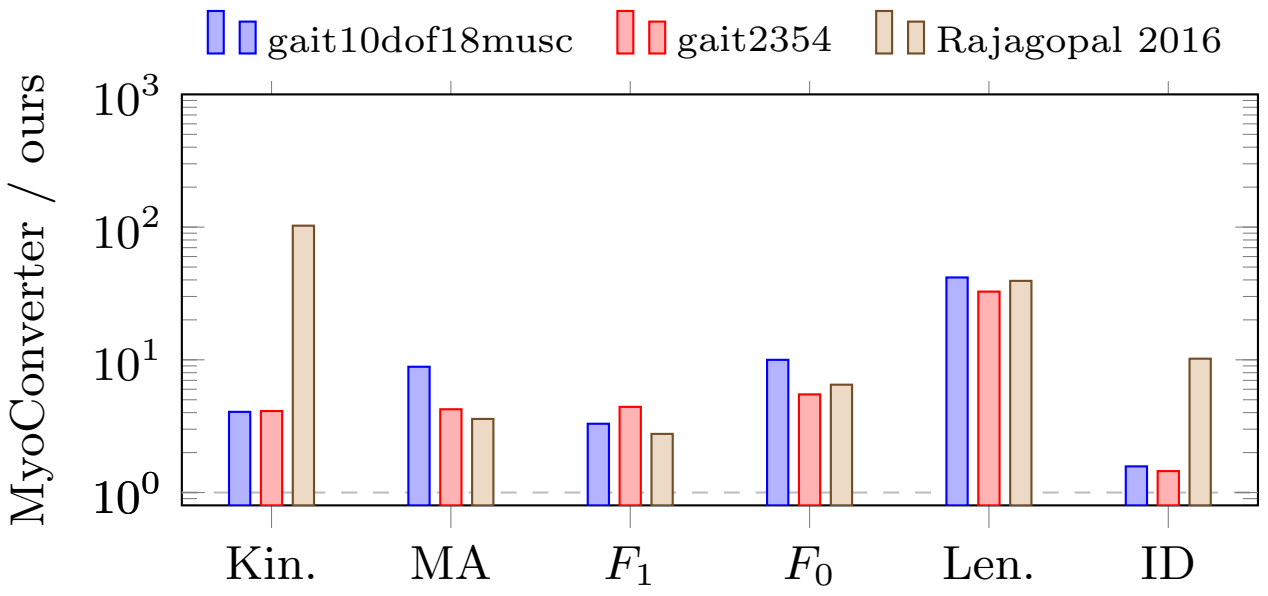

Table~\ref{tab:main} and Fig.~\ref{fig:ratio} compare the two converters on the three gait models. Every pass criterion is met for all three models. The converted bodies are within 0.22~mm and 0.04$^\circ$ of OpenSim in every pose (criterion: 1~mm, 0.5$^\circ$), and so are those of RajagopalLaiUhlrich2023 (0.41~mm), which MyoConverter is unable to convert. No scored muscle--coordinate pair has a larger moment-arm error than MyoConverter's, beyond the tolerance. Four of 152 muscles miss the force criterion against MyoConverter: two hip flexors, only in hip extension beyond $-90^\circ$, and two Rajagopal muscles, only against the better of MyoConverter's left and right copies.

\begin{table}[t]
\centering\small
\setlength{\tabcolsep}{2.6pt}
\caption{Errors relative to OpenSim, osim2mujoco (MyoConverter). Kin.: worst body position over all poses; MA: mean RMS moment-arm error; $F_1$, $F_0$: mean RMS static force error at activation 1 and 0 (\% max isometric force); Len., ID: mean RMS muscle-length error and joint-moment error along the walking trial.}
\label{tab:main}
\begin{tabular}{@{}lccc@{}}
\toprule
 & gait10dof18musc & gait2354 & Rajagopal 2016 \\
\midrule
Kin. (mm) & 0.22 (0.88) & 0.22 (0.89) & 0.15 (15.55) \\
MA (mm) & 0.86 (7.58) & 0.36 (1.54) & 0.46 (1.64) \\
$F_1$ (\%) & 3.1 (10.1) & 3.6 (16.1) & 2.5 (6.9) \\
$F_0$ (\%) & 1.3 (13.2) & 2.9 (15.7) & 1.1 (6.9) \\
Len. (mm) & 0.13 (5.27) & 0.05 (1.64) & 0.37 (14.48) \\
ID (mN$\cdot$m/kg) & 4.7 (7.5) & 2.7 (3.9) & 1.1 (11.2) \\
\bottomrule
\end{tabular}
\end{table}

For the 56 OpenSim model files, the support report predicted the outcome of every file for both converters. osim2mujoco converts 54 (MyoConverter converts 40, for comparison); the two inconvertible files use a \texttt{PointOnLineConstraint}. All mass properties of the converted files match OpenSim within $10^{-9}$, while MyoConverter's differ in 32 of its 40. Furthermore, 24 limit forces are within 0.21\% of their peak, path actuators and springs are within 0.19~mm and 1.6\%, and 66 contact pairs are within $3\times10^{-14}$~m in signed distance. However, contact dynamics fail their criterion; on WalkerModel drops, the pelvis trajectory error is 8.0~mm for a vertical drop (for MuJoCo's default contact parameters, it is 16.2~mm) and 37--62~mm for tilted and sliding drops, which is worse than the defaults in two of three.

\textbf{Speed.} Simulating 1~s of gait10dof18musc walking took 94~ms in MuJoCo and 33.9~s in OpenSim at integrator accuracy $10^{-6}$, a factor of 360 (80 at $10^{-3}$).

\section{Discussion}

Overall, osim2mujoco is able to reproduce lower-limb OpenSim models' kinematics, muscle geometry, static muscle forces, and walking inverse dynamics much better than MyoConverter, and it converts most models distributed with OpenSim. Of the remaining force misses, two occur because OpenSim's own hip-flexor path is discontinuous beyond $-90^\circ$ of hip extension. Meanwhile, the other two occur because MyoConverter's unseeded optimizer fits left and right copies of a muscle differently, so comparing against the better copy is a stricter test. Similarly, MyoConverter's mass errors arise due to its template, which inflates small inertias. Finally, the two-orders-of-magnitude speed-up is what makes conversion worthwhile for reinforcement learning and large-scale optimization.

The main limitation within osim2mujoco is contact dynamics. MuJoCo's soft contact \cite{todorov2014} is a linear spring--damper with Coulomb friction, and parameters fitted to two vertical drops do not generalize to rocking or sliding. Therefore, converted contact parameters should be treated merely as a starting point. Furthermore, MuJoCo muscles have rigid tendons, so static forces cannot always precisely replicate OpenSim's elastic-tendon muscles \cite{millard2013}. Force--velocity behavior and forward simulation of whole movements are not yet validated, as open-loop replay of recorded excitations diverges within milliseconds for both osim2mujoco and MyoConverter. Lastly, our validation was limited to three gait models and OpenSim's example trials. All of this prompts future work in this area to focus on contact closer to Hunt--Crossley, models that are calibrated on rocking and sliding movements, and validation on subject-specific data.

\textbf{Availability.} The code, results, and documentation for osim2mujoco can be found at: \url{https://github.com/wafisharif/osim2mujoco} and \url{https://osim2mujoco.readthedocs.io} (Apache~2.0).

\begingroup
\footnotesize
\setlength{\itemsep}{0pt}

\endgroup

\begin{thebibliography}{15}
\setlength{\itemsep}{0pt}
\bibitem{delp2007} S.~L. Delp et~al., ``OpenSim: Open-source software to create and analyze dynamic simulations of movement,'' \emph{IEEE Trans. Biomed. Eng.}, 54(11):1940--1950, 2007.
\bibitem{seth2018} A.~Seth et~al., ``OpenSim: Simulating musculoskeletal dynamics and neuromuscular control to study human and animal movement,'' \emph{PLoS Comput. Biol.}, 14(7):e1006223, 2018.
\bibitem{song2021} S.~Song et~al., ``Deep reinforcement learning for modeling human locomotion control in neuromechanical simulation,'' \emph{J. NeuroEng. Rehabil.}, 18:126, 2021.
\bibitem{lee2019} S.~Lee et~al., ``Scalable muscle-actuated human simulation and control,'' \emph{ACM Trans. Graph.}, 38(4):73, 2019.
\bibitem{todorov2012} E.~Todorov, T.~Erez, Y.~Tassa, ``MuJoCo: A physics engine for model-based control,'' in \emph{Proc. IEEE/RSJ IROS}, pp.~5026--5033, 2012.
\bibitem{ikkala2022} A.~Ikkala, P.~H\"am\"al\"ainen, ``Converting biomechanical models from OpenSim to MuJoCo,'' in \emph{Converging Clinical and Engineering Research on Neurorehabilitation IV}, pp.~277--281, Springer, 2022.
\bibitem{wang2022} H.~Wang et~al., ``MyoSim: Fast and physiologically realistic MuJoCo models for musculoskeletal and exoskeletal studies,'' in \emph{Proc. IEEE ICRA}, pp.~8104--8111, 2022.
\bibitem{caggiano2022} V.~Caggiano et~al., ``MyoSuite: A contact-rich simulation suite for musculoskeletal motor control,'' in \emph{Proc. L4DC}, PMLR 168:492--507, 2022.
\bibitem{hunt1975} K.~H. Hunt, F.~R.~E. Crossley, ``Coefficient of restitution interpreted as damping in vibroimpact,'' \emph{J. Appl. Mech.}, 42(2):440--445, 1975.
\bibitem{hicks2015} J.~L. Hicks et~al., ``Is my model good enough? Best practices for verification and validation of musculoskeletal models and simulations of movement,'' \emph{J. Biomech. Eng.}, 137(2):020905, 2015.
\bibitem{delp1990} S.~L. Delp et~al., ``An interactive graphics-based model of the lower extremity to study orthopaedic surgical procedures,'' \emph{IEEE Trans. Biomed. Eng.}, 37(8):757--767, 1990.
\bibitem{rajagopal2016} A.~Rajagopal et~al., ``Full-body musculoskeletal model for muscle-driven simulation of human gait,'' \emph{IEEE Trans. Biomed. Eng.}, 63(10):2068--2079, 2016.
\bibitem{thelen2006} D.~G. Thelen, F.~C. Anderson, ``Using computed muscle control to generate forward dynamic simulations of human walking from experimental data,'' \emph{J. Biomech.}, 39(6):1107--1115, 2006.
\bibitem{todorov2014} E.~Todorov, ``Convex and analytically-invertible dynamics with contacts and constraints: Theory and implementation in MuJoCo,'' in \emph{Proc. IEEE ICRA}, pp.~6054--6061, 2014.
\bibitem{millard2013} M.~Millard et~al., ``Flexing computational muscle: Modeling and simulation of musculotendon dynamics,'' \emph{J. Biomech. Eng.}, 135(2):021005, 2013.
\end{thebibliography}
\end{document}